\documentclass[aps,prd,reprint,superscriptaddress,amsmath,amssymb,nofootinbib]{revtex4-2}

\usepackage{tikz}
\usetikzlibrary{arrows.meta,positioning,calc}
\usepackage[colorlinks=true,linkcolor=blue,citecolor=blue,urlcolor=blue]{hyperref}
\usepackage{comment}
\usepackage{orcidlink}
\usepackage{tikz}
\usepackage[compat=1.1.0]{tikz-feynman}
\usepackage{slashed}
\usepackage{soul}
\usepackage{enumitem}

\usepackage[normalem]{ulem}

\definecolor{xuorange}{RGB}{200,75,0}

\allowdisplaybreaks

\begin{document}

\hfill P3H-26-117,~TTP26-053,~KA-TP-51-2026

\title{QCD Corrections to the Off-Shell-Top Induced Charged-Higgs Decay $H^\pm\to Wb\bar b$}

\author{Andreas Crivellin\, \orcidlink{0000-0002-6449-5845}}
\email{andreas.crivellin@icrea.cat}
\affiliation{Grup de F\'isica Te\`orica, Departament de F\'isica, Universitat Aut\`onoma de Barcelona, 
E-08193 Bellaterra (Barcelona), Spain}
\affiliation{ICREA, Instituci\'o Catalana de Recerca i Estudis Avan\c{c}ats,\\
Passeig de Llu\'{\i}s Companys 23, 
08010 Barcelona, Spain}

\author{Xiyuan Gao\, \orcidlink{0000-0002-1361-4736}}
\email{xiyuan.gao@lnf.infn.it}
\affiliation{Istituto Nazionale di Fisica Nucleare (INFN),\\
Laboratori Nazionali di Frascati, C.P. 13, 00044 Frascati, Italy
}
\affiliation{Institut für Theoretische Teilchenphysik (TTP),\\
Karlsruhe Institute of Technology (KIT),
76128 Karlsruhe, Germany}

\author{Yingxuan Xu\,\orcidlink{0000-0001-6135-8864}}
\email{yingxuan.xu@kit.edu}
\affiliation{Institute for Theoretical Physics (ITP),\\
Karlsruhe Institute of Technology (KIT),
76128 Karlsruhe, Germany}

\begin{abstract}
Charged Higgs bosons with masses below the top-bottom threshold can still have a sizable branching ratio into an off-shell top quark, i.e.~$H^\pm\to t^*b\to Wb\bar b$. For this decay, only leading-order predictions are analytically available, and even these are restricted to the limit $m_b=\Gamma_t=0$. Thus, the branching ratio has sizable uncertainties due to missing higher-order QCD corrections and is not reliable close to threshold ($m_{H^\pm}\approx m_b+m_t$). We first derive an analytic expression for the leading-order decay width including bottom-quark mass and top-quark width effects. Then, we calculate fully analytic next-to-leading-order QCD corrections to both the $W$-boson energy spectrum and the total decay width for $m_b=\Gamma_t=0$. To our knowledge, this is the first application of the optical theorem to a two-loop four-point amplitude with full dependence on four independent scales. The QCD corrections increase the decay width by about 10\% at $m_{H^\pm}=100$\,GeV and by 25\% near threshold, while reducing the scale uncertainty from $\approx$20\% to a few percent. Finally, we present updated predictions for charged Higgs branching fractions in the type-I two-Higgs-doublet model and the real Higgs triplet model to illustrate the phenomenological relevance of our results.
\end{abstract}
\maketitle

\section{Introduction}

The minimality of the Standard Model (SM) Higgs sector is not guaranteed by any symmetry principle, and electroweak precision constraints and Higgs signal-strength measurements only tell us that spontaneous symmetry breaking is mainly driven by a $SU(2)_L$ doublet scalar.  In fact, a plethora of extensions of it have been proposed in the literature (see e.g.~Ref.~\cite{Robens:2025nev} for a recent review) and interesting indications for new Higgs bosons at the electroweak scale have been accumulated~\cite{Crivellin:2026eyk}. Many of these beyond-the-SM theories include charged Higgs bosons, in particular models with Higgs doublet~\cite{Lee:1973iz,Fayet:1974pd,Fayet:1977yc,Haber:1984rc,Kim:1986ax,Peccei:1977hh,Turok:1990zg} and triplets~\cite{Konetschny:1977bn,Cheng:1980qt,Lazarides:1980nt,Schechter:1980gr,Magg:1980ut,Mohapatra:1980yp,Chardonnet:1993wd}. As the top Yukawa coupling is the only one of order unity in the SM, this suggests that it is also the dominant coupling of new Higgs bosons. This can make the branching ratio for the decay $H^\pm\to t^*b\to Wb\bar b$ sizable despite the suppression by its off-shellness (denoted by a $^*$). Therefore, the precision of its theoretical prediction is crucial, not only for predicting Br$(H^\pm\to t^*b)$, but for all branching ratios as the error propagates. 

While the QCD corrections for $\Gamma(H^\pm\to tb)$ above the $tb$ threshold have been calculated at next-to-leading order (NLO)~\cite{Djouadi:1994gf} and (numerically) at next-to-next-to-leading order (NNLO)~\cite{Shen:2022yuo}, below threshold only the leading-order (LO) results are known analytically. In fact, only partial numerical calculation has been performed in Ref.~\cite{Bi:1999hp}. However, the final result is only provided in terms of a plot showing the widths at LO and NLO for some benchmark points. Furthermore, even the LO result is not known analytically for $m_b\neq0$ and $\Gamma_t\neq0$. This results in sizable theory uncertainties, especially close to threshold.

Let us illustrate the impact of this theory uncertainty on Br$(H^\pm\to t^*b)$ for two simple and predictive cases: the type-I 2HDM~\cite{Glashow:1976nt,Barger:1989fj} and the SM model extended by an $SU(2)_L$, $Y=0$ triplet scalar, the $\Delta$SM~\cite{Ross:1975fq,Gunion:1989ci}. In both cases, the (dominant) branching ratios of the charged Higgs are only a function of its mass $m_{H^\pm}$ as the partial widths all depend in the same way on the same parameters ($\tan\beta$ for the type-I 2HDM and $v_\Delta$, the vacuum expectation value of the triplet~\cite{Ashanujjaman:2024lnr} for the $\Delta$SM) such that they cancel in the ratios. The uncertainty due to missing higher-order QCD corrections is estimated by varying the renormalization scale between $m_t/4$ and $4m_t$ and found to be around $20\%-30\%$ between $m_{H^\pm}=100$\,GeV and the $\bar t b$ threshold (see Fig.~\ref{K-factor}).\footnote{For the analogous decay $h\to tt^*$ (where $h$ is a hypothetical SM Higgs but with an arbitrary mass) the Yellow report~\cite{LHCHiggsCrossSectionWorkingGroup:2013rie} even quotes an uncertainty of $O(30\%)$ for a Higgs mass $\approx 50$\,GeV away from the $t\bar t$ threshold. However, this uncertainty originates from the error of the top mass, which, at the time of writing, was much larger.} This uncertainty has important phenomenological consequences. For example, it has a direct impact on the limits obtained from searches for $pp\to t\bar t$ with $t\to H^\pm b$ and $H^\pm \to t^*b$~\cite{Ashanujjaman:2026tts} and affects the significance of the global fit to di-photon excesses pointing towards a 152\,GeV Higgs candidate~\cite{Crivellin:2021ubm} in the $\Delta$SM~\cite{Ashanujjaman:2024pky,Crivellin:2024uhc}.

\begin{figure}[t]
\centering
\resizebox{0.47\linewidth}{!}{%
\begin{tikzpicture}[every node/.append style={font=\Large}]
\begin{feynman}
    \vertex (h) at (-2,0) {$H^+$};
    \vertex (v) at (0,0);
    \vertex (u1) at (1.6,-0.8);
    \vertex (u2) at (2.8,-1.4);
    \vertex (bbar) at (4.4,-2.2) {$\bar b$};
    \vertex (t2) at (2.4,1.2);
    \vertex (b1) at (3.4,1.0);
    \vertex (b) at (4.4,0.8) {$b$};
    \vertex (g) at (4.4,-0.8);
    \vertex (w) at (3.5,2.5) {$W^+$};
    \diagram*[medium, thick]{
        (h) -- [scalar, line width=1.2pt] (v),
        (v) -- [anti fermion] (u1)
            -- [anti fermion] (u2)
            -- [anti fermion] (bbar),
        (v) -- [fermion] (t2)
            -- [fermion] (b1)
            -- [fermion] (b),
        (t2) -- [boson] (w),
        (u2) -- [gluon, red, line width=1pt] (g),
        (b1) -- [gluon, blue, line width=1pt] (u1),
    };
    \fill[red]  (u2) circle (1.5pt);
    \fill[blue] (u1) circle (1.5pt);
    \fill[blue] (b1) circle (1.5pt);
    \node[right, red] at (g) {$g$};
    \node[above left, blue] at (2.5,0.1) {$g$};
    \node[above left] at (1.2,0.6) {$t^*$};
\end{feynman}
\end{tikzpicture}%
}
\hfill
\resizebox{0.47\linewidth}{!}{%
\begin{tikzpicture}[every node/.append style={font=\Large}]
\begin{feynman}
    \vertex (bl) at (0,0);
    \vertex (br) at (3.6,0);
    \vertex (tl) at (0,2.4);
    \vertex (tr) at (3.6,2.4);
    \vertex (gb) at (1.45,0);
    \vertex (gt) at (2.15,2.4);
    \vertex (h1) at (-1.4,-1.4) {$H^+$};
    \vertex (h2) at (5.0,-1.4) {$H^+$};
    \vertex (w1) at (-1.4,3.8) {$W^-$};
    \vertex (w2) at (5.0,3.8) {$W^-$};
    \diagram*[medium, thick]{
        (h1) -- [scalar, line width=1.2pt] (bl),
        (br) -- [scalar, line width=1.2pt] (h2),
        (w1) -- [boson] (tl),
        (tr) -- [boson] (w2),
        (bl) -- [fermion] (tl)
             -- [fermion] (gt)
             -- [fermion] (tr)
             -- [fermion] (br)
             -- [fermion] (gb)
             -- [fermion] (bl),
        (gb) -- [gluon, line width=1pt] (gt),
    };
    \node[left]  at (0,1.2)   {$t^*$};
    \node[right] at (3.6,1.2) {$t^*$};
    \node[above] at (0.9,2.4) {$b$};
    \node[above] at (2.9,2.4) {$b$};
    \node[below] at (0.7,0)   {$b$};
    \node[below] at (2.8,0)   {$b$};
    \node[right] at (2.05,1.2) {$g$};
\end{feynman}
\end{tikzpicture}%
}
\caption{Left: Examples of Feynman diagrams showing the real (red) and virtual (blue) corrections to $H^\pm\to W b\bar b$. Right: a corresponding diagram for their unified representation in terms of the two--loop forward-scattering amplitude whose imaginary part corresponds to the decay width via the optical theorem.}
\label{fig:diagrams}
\end{figure}
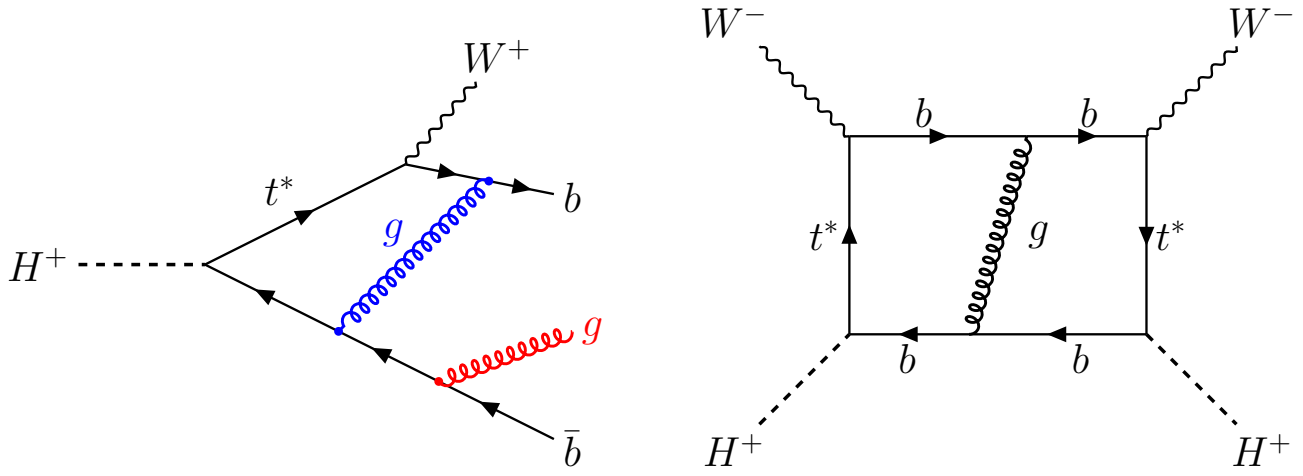

Therefore, the goal of this letter is to reduce the theoretical uncertainty of $\Gamma(H^\pm\to t^*b)$ by calculating the NLO QCD corrections (see Fig.~\ref{fig:diagrams}). For this, we will use the optical theorem such that the imaginary part of the $W$-$H^\pm$ forward scattering amplitude can be utilised to obtain the total width. As we will see, this method efficiently evaluates the integrals by reducing them to the standard basis via integration-by-parts methods. However, it has never been applied before to this challenging case involving two-loop diagrams with four external legs and four mass scales.

\section{Method and Calculation}

At LO, the decay width is given by~\cite{Djouadi:1995gv, Moretti:1994ds}:
{\small
\begin{equation}
\begin{aligned}
\Gamma_{H^+}^{\mathrm{LO}}
={}&
\frac{3y_R^2G_Fm_W^2m_{H^{\pm}}}{128\sqrt{2}\pi^3}
\Biggl\{
\frac{\kappa_W}{\kappa_t^2}
(4\kappa_W\kappa_t+3\kappa_t-4\kappa_W)
\\
&\quad\times
\log\frac{\kappa_W(\kappa_t-1)}{\kappa_t-\kappa_W}
+\frac{\kappa_t}{\kappa_W}
(3\kappa_t^2-4\kappa_t-3\kappa_W^2+1)
\\
&\quad\times
\log\frac{\kappa_t-1}{\kappa_t-\kappa_W}
-\frac{5\kappa_t}{2\kappa_W}
+\kappa_t\left(4-\frac{3}{2}\kappa_W\right)
\\
&\quad+
\frac{1-\kappa_W}{\kappa_t\kappa_W}
\left(
3\kappa_t^3-\kappa_t\kappa_W
-2\kappa_t\kappa_W^2+4\kappa_W^2
\right)
\Biggr\},
\end{aligned}
\label{BrLO}
\end{equation}}
where $\kappa_t=m_t^2/m_{H^{\pm}}^2$, $\kappa_W=m_W^2/m_{H^{\pm}}^2$, and $y_R$ is the coupling strength for the $\bar b_L t_RH^-$ interaction.\footnote{Note that the masses should be taken in the on-shell scheme while $y_R$ is a running Yukawa coupling in the $\bar{\rm MS}$ scheme. In generic 2HDMs (see e.g.~\cite{Crivellin:2013wna} for a review), the charged Higgs couples both to $\bar b_L t_RH^-$ and $\bar b_R t_LH^-$ with independent and free strength. However, in models with natural flavour conservation~\cite{Glashow:1976nt} (including the $\Delta$SM) or flavour alignment~\cite{Pich:2009sp}, the corresponding coupling $g_L$ is proportional to $m_b$, and we therefore neglect it in the following.} The bottom quark mass and the top quark width are neglected here, and in fact the corresponding formulae are not known. In a first step, we close this gap by calculating the LO width keeping both $m_b$ and $\Gamma_t$ non-zero. As the result is quite lengthy and involves elliptic integrals, it is shown in the appendix~\ref{appendLOwidth}, together with a brief outline of the calculation.

Next, the QCD corrections to $H^+\to t^*\bar b\to W^+ b \bar b$ can be calculated by two different approaches. First, in the direct calculation by combining one-loop virtual QCD corrections to the three-body decay $H^+\to W^+ b\bar b$ and the (tree-level) four-body decay involving real-gluon emission $H^+\to W^+ b\bar b g$. Alternatively, by the optical theorem, one can obtain the differential and total decay widths from the imaginary part of the corresponding multi-loop amplitude~\cite{Braaten:1988hc, Braaten:1991qm}. While in a direct calculation, real and virtual corrections involve different phase spaces and singularities, often requiring process-specific treatments, the optical theorem instead unifies them into the imaginary part of a single forward amplitude. This allows us to exploit established techniques for multi-loop scattering amplitudes, providing a systematic approach.

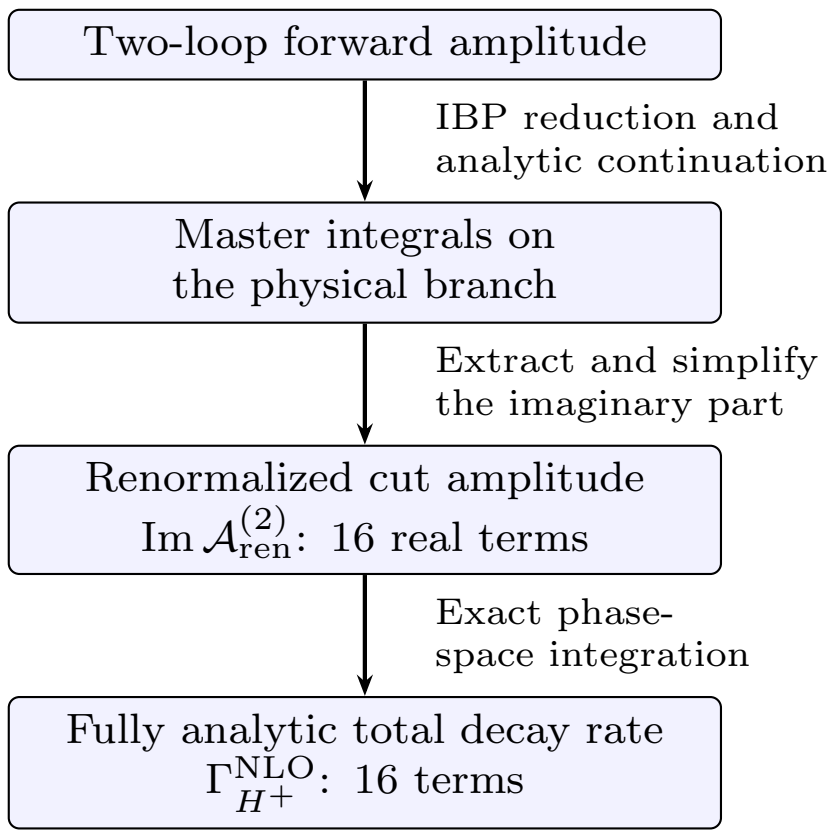
\begin{figure}[t]
\centering
\begin{tikzpicture}[
  box/.style={draw, rounded corners=2pt, align=center, font=\footnotesize,
              text width=4.5cm, inner sep=3pt, fill=blue!5},
  lab/.style={font=\scriptsize, execute at begin node={\hyphenpenalty=10000\relax}, align=left, text width=3.2cm, anchor=west},
  arr/.style={-{Stealth[length=4pt]}, thick},
  node distance=8mm]
\node[box] (a) {Two-loop forward amplitude};
\node[box, below=of a] (b) {Master integrals on the physical branch};
\node[box, below=of b] (c) {Renormalized cut amplitude\\ $\operatorname{Im}\mathcal{A}^{(2)}_{\text{ren}}$: 16 real terms};
\node[box, below=of c] (d) {Fully analytic total decay rate\\ $\Gamma_{H^+}^{\text{NLO}}$: 16 terms};
\foreach \p/\q/\t in {a/b/{IBP reduction and analytic continuation},
                      b/c/{Extract and simplify the imaginary part},
                      c/d/{Exact phase-space integration}}{
  \draw[arr] (\p.south) -- (\q.north);
  \node[lab] at ($(\p.south)!0.5!(\q.north)+(0.35,0)$) {\t};
}
\end{tikzpicture}
\caption{From multi-loop forward amplitudes to analytic inclusive decay rates.}
\label{fig:chain}
\end{figure}

To be more specific, we relate the differential decay width $d\Gamma_{H^\pm}/d{E_W}$ to the imaginary part of the forward-scattering amplitude $
    H^\pm(p_1) W(p_2)\to H^\pm(p_1) W(p_2)\,,$
(i.e.~the incoming and outgoing momenta of \(H^+\) coincide, and likewise for the \(W^-\) bosons) via the optical theorem:
\begin{align}
\frac{d\Gamma({H^\pm\to Wb\bar b(g)})}{dE_W}
=&\frac{\sqrt{\lambda}}{8\pi^2m_{H^\pm}^2}\operatorname{Im}\mathcal{A}(H^\pm W\to H^\pm W)\,.
\label{eq:Gamma}
\end{align}
with $\lambda=(s-m_{H^{\pm}}^2-m_W^2)^2-4m_{H^{\pm}}^2m_W^2,$ and $s=(p_1-p_2)^2$. A representative two-loop diagram is shown on the right of Fig.~\ref{fig:diagrams}. Because $m_{H^{\pm}}$ can be close to $m_t$, rendering an expansion in $m_{H^{\pm}}/m_t$ infeasible, we need to evaluate diagrams with four external legs at two loops with four mass scales. While recent advances include the evaluation of physical processes involving three-loop~\cite{Fael:2026fxp, Chen:2024amk, Davies:2021kex} and four-loop~\cite{Chen:2023dsi, Egner:2024azu} integrals with two mass scales and four legs~\cite{Davies:2021kex,Fael:2026fxp}, the case of two loops, four legs and four scales has not been studied yet. 
The workflow to perform this calculation is shown in Fig.~\ref{fig:chain} and detailed in the following.


The two-loop diagrams are generated with FeynArts~\cite{Hahn:2000kx}. We discard diagrams that cannot develop an imaginary part, such as the ones obtained from the diagram on the right of Fig.~\ref{fig:diagrams} by exchanging top and bottom quarks, since they do not contribute to the optical theorem. In addition, we neglect the small bottom-quark mass and top width while retaining the four independent heavy mass scales, $m_{H^{\pm}}$, $m_W$, $m_t$ and $s$. The colour, Dirac and Lorentz algebra is performed with FeynCalc~\cite{Shtabovenko:2020gxv,Shtabovenko:2023idz}, including the tensor reduction for which we performed the sum over the $W$ polarisations. 

\subsection{Reduction to Master integrals}

The amplitude involves many two-loop Feynman integrals, but only a small number of them are independent. Using IBP identities~\cite{Chetyrkin:1981qh,Tkachov:1981wb,Laporta:2000dsw,Maierhofer:2017gsa}, all scalar integrals in the amplitude can be reduced to a set of master integrals $\vec J$. The choice of these master integrals is not unique. A standard approach is to construct differential equations~\cite{Kotikov:1990kg,Gehrmann:1999as} in the kinematic variables, collectively denoted by $\mathcal{V}$. These equations take the form $d\vec J=M(\epsilon,\mathcal{V})\,\vec J$, where $\epsilon=(4-d)/2$ is the dimensional regulator and $M$ is a matrix of rational functions. In a generic basis, the dependence on $\epsilon$ and $\mathcal{V}$ is entangled, making the equations difficult to solve. The canonical basis $\vec I=T\vec J$~\cite{Henn:2013pwa} instead brings them into a simpler form $d\vec I=\epsilon\,dA\,\vec I$, where $T$ is the change-of-basis matrix and $A$ is a matrix of logarithms. The equations can then be solved order by order in $\epsilon$, with each order being obtained by one additional integration. 
We note that directly reducing the Feynman integrals onto the canonical basis is difficult. To avoid this, we adopt the basis of Feynman integrals from Ref.~\cite{DiVita:2017xlr} that is closely aligned with the canonical basis with the translation calculated therein. 



The explicit form of the master integrals are expressed in terms of multiple polylogarithms (MPLs)~\cite{Goncharov:1998kja,Remiddi:1999ew}, defined recursively by
\begin{equation}
G(a_1,\ldots,a_n;x)=\int_0^x\frac{dt}{t-a_1}\,G(a_2,\ldots,a_n;t),
\label{eq:G}
\end{equation}
with $G(\,;x)=1$. The number of integrations ($n$) is called the weight, while the $a_i$, independent of $x$, are called letters. MPLs generalise familiar functions such as $\log x=G(0;x)$, $\log(1-x/a)=G(a;x)$ and $\mathrm{Li}_2(x)=-G(0,1;x)$. In our case, the letters $a_i$ are taken from the alphabet $\{0,\,-s/m_{H^{\pm}}^2,\,-s/m_W^2,\,1/[z(1-\bar z)],1/[(1-z)\bar z]\},$ and $x=-s/m_t^2$.


Calculating the decay width requires the master integrals in the physical region $s>0$, whereas Ref.~\cite{DiVita:2017xlr} provides them only for $s<0$. While for rational functions continuation between these regions is straightforward, the values of MPLs depend on the path along which $s$ is continued. The simplest example is the logarithm $\log(-s)$, which is real for $s<0$. Continuing $s$ to positive values through the upper or lower half-plane gives $\log s-i\pi$ or $\log s+i\pi$, respectively. Here, the problem becomes much more involved, since the continuation must be consistent for the MPLs involved.

The MPLs involve the square root of the Källén function. Following Ref.~\cite{DiVita:2017xlr}, it is rationalized by introducing $z$ and $\bar z$ through $m_W^2=s\,z\bar z$ and $m_{H^{\pm}}^2=s(1-z)(1-\bar z)$. These variables satisfy $\lambda=s^2(z-\bar z)^2$, making all MPL letters rational. However, the canonical integrals contain $r=-s(z-\bar z)$, which equals $+\sqrt\lambda$ for $s<0$ but $-\sqrt\lambda$ for $s>0$. Then, the causal prescription of the Feynman propagators requires $s\to s+i0$, which fixes the MPL branches, while the square root must be taken as $r=-\sqrt\lambda$.


The master integrals contain MPLs with weights up to four. Rewriting these functions in terms of classical (standard) poly-logarithms (${\rm Li}_s(z)$) leads to very lengthy expressions. Even after taking only their imaginary parts, the resulting expressions are extremely long, because identities among poly-logarithms hide many cancellations. Multiplying these expressions by the corresponding IBP reduction coefficients further increases their complexity, making subsequent simplification practically impossible.

We avoid this difficulty by taking the imaginary parts already at the level of MPL. This is possible since, in the kinematic region of interest, the only MPLs appearing have imaginary parts
\begin{equation}
\begin{aligned}
\operatorname{Im}G(a_i,a_j,a_k,0;x)
=&-\pi G(-a_i,-a_j,-a_k;-x)\\
&+\frac{\pi^3}{6}\delta_{a_j,0}\delta_{a_k,0}G(-a_i;-x),\\
\operatorname{Im}G(a_i,a_j,0;x)
=&-\pi G(-a_i,-a_j;-x)\\
&+\frac{\pi^3}{6}\delta_{a_i,0}\delta_{a_j,0},\\
\operatorname{Im}G(a_i,0;x)
=&-\pi G(-a_i;-x),\\
\operatorname{Im}G(0;x)
=&-\pi.
\end{aligned}
\end{equation}
In particular, the master integrals contain MPLs with argument $x=-s/m_t^2$, which is negative for our kinematic configuration. Furthermore, for $m_{H^{\pm}}<m_t$, all non-zero letters are real and smaller than $x$, so that they are not contained in the integration from $0$ to $x$ in Eq.~\eqref{eq:G}. Consequently, only MPLs whose last letter is $0$ have an imaginary part. The resulting imaginary parts, still expressed in terms of MPL, can be brought into a Lyndon basis~\cite{Blumlein:2003gb,Duhr:2014woa} by means of the shuffle relations.

\begin{figure}
    \centering
    \includegraphics[width=0.95\linewidth]{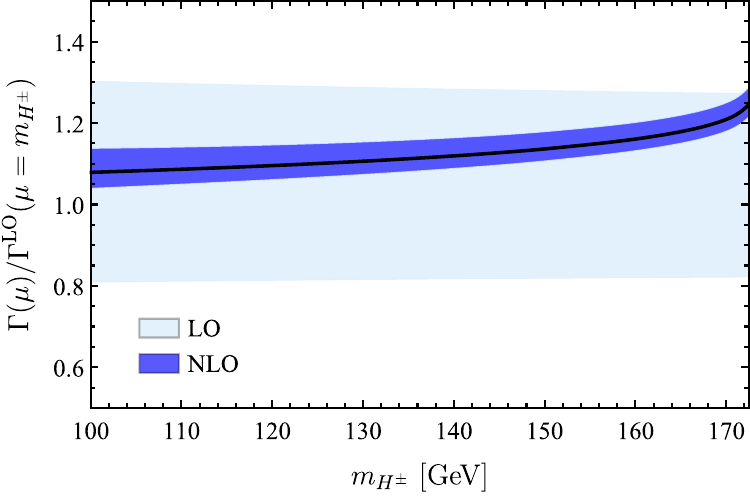}
    \caption{$\Gamma(\mu)/\Gamma^{\rm LO}(\mu=m_{H^\pm})$ (for $m_b=\Gamma_t=0$) where $\mu$ is varied between $1/4 m_{H^\pm}$ and $4m_{H^\pm}$, with $\Gamma(\mu)$ being the LO (light-blue) and the NLO result (dark blue). The $k$ factor (solid black line), i.e.~the relative shift induced by the NLO correction, rises from around 10\% at $m_{H^\pm}=100$\,GeV to 25\% for a charged Higgs mass close to threshold.}
    \label{K-factor}
\end{figure}

The obtained amplitude $\operatorname{Im}\mathcal{A}^{(2)}(H^+W^-\to H^+W^-)$ contains $1/\epsilon$ poles, which are canceled by standard renormalization
\begin{equation}
\begin{aligned}
\operatorname{Im}\mathcal{A}^{(2)}_{\text{ren}}~=&~\operatorname{Im}\mathcal{A}^{(2)}-\left(\delta m_t \frac{\partial}{\partial m_t}+\delta y_R \frac{\partial}{\partial y_R}\right)\operatorname{Im}\mathcal{A}^{(1)}
\end{aligned}
\end{equation}
Here, $\mathcal{A}^{(1)}(H^+W^-\to H^+W^-)$ is the LO scattering amplitude, $\delta m_t$ and $\delta y_R$ denote the QCD counterterms, which we chose in the on-shell and $\bar{\rm MS}$ schemes, respectively (as this is known to lead to better convergence properties).
The observed cancellation of the $1/\epsilon$ poles provides a non-trivial consistency check of our calculation. Note that one needs to calculate $\operatorname{Im}\mathcal{A}^{(1)}(H^+W^-\to H^+W^-)$ to order $\epsilon$ such that the finite term ($O(\epsilon^0)$) obtained by multiplying with the $1/\epsilon$ part of counterterm, is retained.

The renormalized amplitude $\operatorname{Im}\mathcal{A}^{(2)}_{\text{ren}}$ contains MPLs with weights up to three. A further reduction is achieved by exploiting the symmetry under $z\leftrightarrow\bar z$. Since exchanging the two roots leaves the physical kinematics unchanged, $\operatorname{Im}\mathcal{A}^{(2)}_{\text{ren}}$ must also remain unchanged. This allows us to organize the MPLs according to their symmetry, such that the final expression for $\operatorname{Im}\mathcal{A}^{(2)}_{\text{ren}}$, given in Appendix~\ref{analyticexpressions2} is about two pages long.

\subsection{Phase Space Integration}

At $\mathcal{O}(\alpha_s)$, the differential and total decay rates are given by
\begin{equation}
\begin{aligned}
    \frac{d\Gamma_{H^+}^{\alpha_s}}{d E_W}~&=~\frac{|\mathbf p_W|}{4\pi^2m_{H^{\pm}}} \operatorname{Im}\mathcal{A}^{(2)}_{\text{ren}}\\
    \Gamma_{H^+}^{\alpha_s}~&=~\frac{1}{4\pi^2m_{H^{\pm}}}\int  d|\mathbf p_W|
\frac{|\mathbf p_W|^2}{E_W} \operatorname{Im}\mathcal{A}^{(2)}_{\text{ren}}.
\end{aligned}
\end{equation}
Here, $\mathbf p_W$ is the three-momentum of the $W$ boson which is $|\mathbf p_W|=\sqrt\lambda/(2m_{H^{\pm}})$ in the $H^\pm$ rest frame.

\begin{figure}
    \centering
    \includegraphics[width=0.95\linewidth]{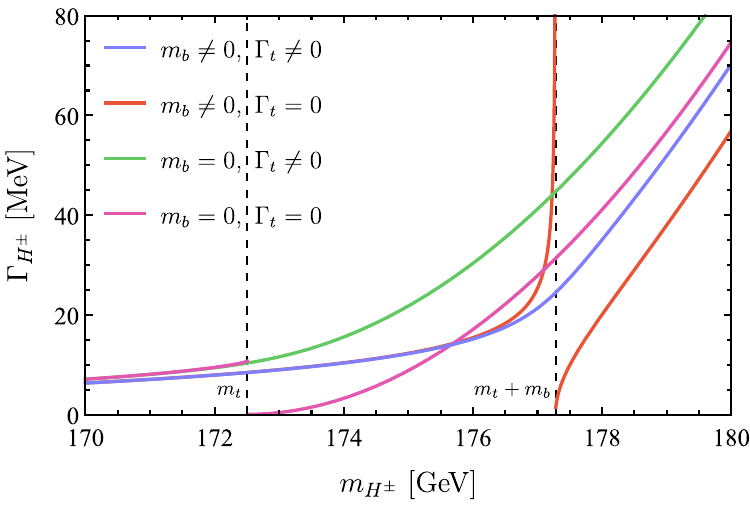}
    \caption{Partial width $\Gamma(H^\pm\to t^{(*)}b)$ at LO in units of MeV normalized to $y_R(\mu=m_t)=1$ as a function of $m_{H^\pm}$. From the four cases that can be constructed from $m_b$ and $\Gamma_t$ being zero or having their physical values, one can see that close to threshold (dashed vertical lines) it is crucial to include both effects, as can be done analytically with Eq.~(\ref{BrLO}) for the first time.}
    \label{Threshold}
\end{figure}

Integrating $\operatorname{Im}\mathcal{A}^{(2)}_{\text{ren}}$ is challenging due to the lack of a general method for integrating MPLs which are multiplied by rational or algebraic functions. In principle, the recursive definition~\eqref{eq:G} provides a way to perform such integrals. This works when the prefactors can be decomposed into poles of the form $1/(s-a_j)$ and the MPL letters are independent of $s$. However, neither condition is satisfied here: The phase-space measure and $\operatorname{Im}\mathcal{A}^{(2)}_{\text{ren}}$ involve the square root of the Källén $\sqrt\lambda$, which is not rational in $s$, and the MPL letters depend on $z$ and $\bar z$, carrying an implicit $s$ dependence. The theory of iterated integrals on moduli spaces~\cite{Brown:2008um,Brown:2009ta} provides a framework with fewer restrictions on its applicability.

\begin{figure*}
    \centering
    \includegraphics[width=0.99\linewidth]{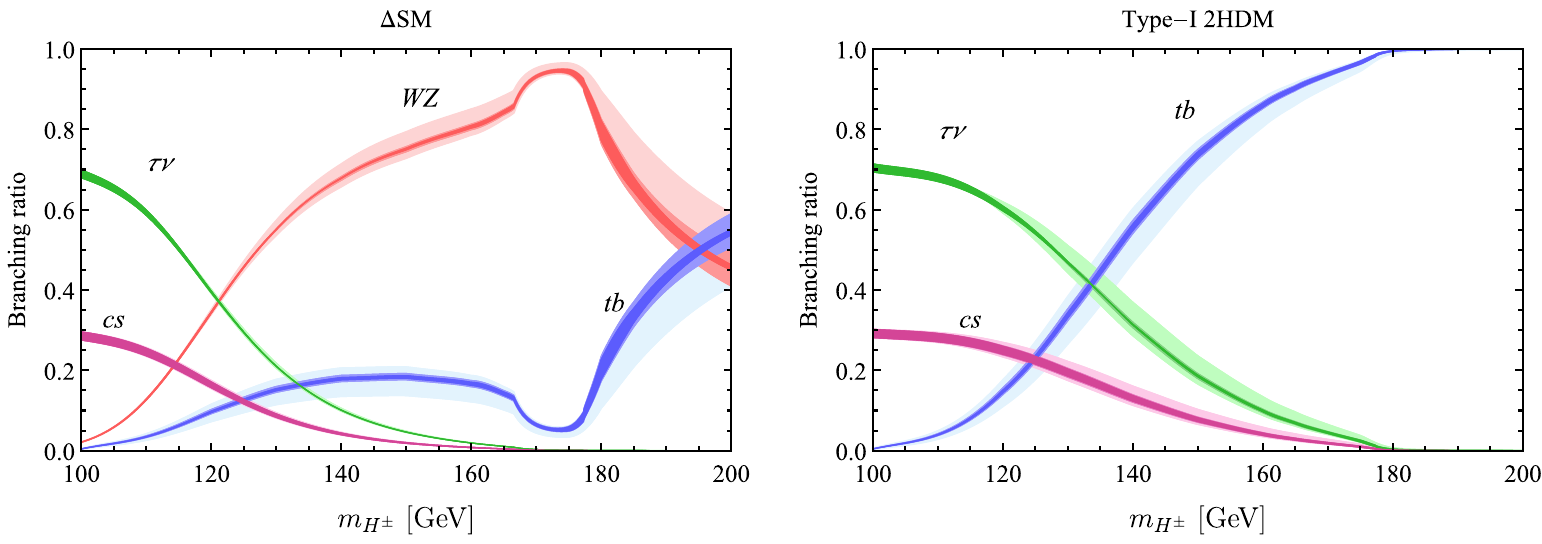}
    \caption{Branching ratios for the dominant charged Higgs decays as a function of $m_{H^\pm}$ in the $\Delta$SM (left) and the type-I 2HDM (right). The light bands show the uncertainty of the LO calculation, the darker bands the NLO result, while the dark (thin) bands correspond to the central value of the NLO prediction taking only into account the uncertainty originating from the measurements of the top mass.}
    \label{BRplot}
\end{figure*}

For our integral, (a) $\sqrt\lambda$ can be rationalised and (b) all MPL letters and rational prefactors can be decomposed into simple poles. The crucial observation is that all these requirements are satisfied
simultaneously by the rapidity $\eta$ of the $W$ in the $H^\pm$ rest frame,
defined by $E_W=m_W\cosh\eta$.
Introducing $y=e^{-\eta}$, with $m_W/m_{H^{\pm}}<y<1$, gives
\begin{equation}
\begin{gathered}
\sqrt\lambda=\frac{m_{H^{\pm}}m_W(1-y^2)}{y},\\
s=\frac{(m_{H^{\pm}}-m_Wy)(m_{H^{\pm}}y-m_W)}{y},\\
z=-\frac{m_Wy}{m_{H^{\pm}}-m_Wy},\qquad
\bar z=-\frac{m_W}{m_{H^{\pm}}y-m_W}.
\end{gathered}
\label{eq:y}
\end{equation}
In this single variable, the Källén square root becomes rational, while $s$, $z$, and $\bar z$ become ratios of linear factors. Consequently, every moving MPL letter and every denominator in the 16 rational prefactors factorizes into linear factors in $y$. The complete phase-space integrand is therefore linearly reducible. The MPLs can now be rewritten in $y$ using the fibration basis~\cite{Brown:2009ta,Panzer:2014caa}. This allows the phase-space integration to be performed term by term analytically~\cite{Panzer:2014caa,Giroux:2026tgd}.

The integration raises the maximum weight of the expression from three for the renormalized amplitude to four for the total NLO decay width $\Gamma_{H^\pm}^{\text{NLO}}$. We show the explicit expressions in Appendix~\ref{analyticexpressions}. The MPLs involved in the expressions can be expanded in terms of the logarithms $\log$, polylogarithms, $ \mathrm{Li}_n (n\leq4),$ and a type of harmonic polylogarithm, represented by $\mathrm{Li}_{2,2}$. 
The corresponding reduction formulas can be found in Ref.~\cite{Frellesvig:2016ske}.

$\Gamma_{H^+}^{\text{NLO}}$ contains MPLs of $\kappa_t^{-1}$ with five letters, $\{0,\,1,\,\kappa_W^{-1},\,\pm\kappa_W^{-1/2}\}$, which are closely related to the kinematics of the decay. These connections provide an independent consistency check of the analytic result. For example, the letters $\kappa_t^{-1}=1$ ($m_t=m_{H^{\pm}}$) and $\kappa_t^{-1}=\kappa_W^{-1}$ ($m_t=m_W$) mark the thresholds for the on-shell processes $H^+\to t\bar b$ and $t\to W^+b$, respectively. The letter $\kappa_t^{-1}=\kappa_W^{-1/2}$ ($m_t^2=m_{H^{\pm}}m_W$) arises when two moving singularities merge at the phase-space boundary where the $W$ is at rest, while $\kappa_t^{-1}=0$ describes the decoupling limit $m_t\to\infty$. Finally, $\kappa_t^{-1}=-\kappa_W^{-1/2}$ arises when the same two singularities merge at the other zero of $\lambda$, $s=(m_{H^{\pm}}+m_W)^2$, which lies outside the decay region. 

\section{Results}

First, recall that one should take the top-quark (and the $b$-quark mass in the LO result) originating from phase space on-shell while the Yukawa coupling $y_R$ is a running quantity in the $\bar{\rm MS}$ scheme in order to achieve a faster convergence of the perturbation theory. We will set for simplicity $y_R(\mu=m_t)=1$ while its scale dependence fully propagates to the width at LO. However, expanding in $\alpha_s$, the $\mu$ dependence of the $\alpha_s^1$  terms should vanish at NLO, which we explicitly verified. The remaining $\mu$ dependence from higher powers in $\alpha_s$ can then be used to estimate the residual error due to missing higher-order corrections. This is illustrated in Fig.~\ref{K-factor} by considering $\Gamma(\mu)/\Gamma^{\rm LO}(\mu=m_{H^\pm})$ , where one can see the desired reduction of the scale uncertainty by comparing LO to NLO through varying $\mu$ between $1/4 m_{H^\pm}$ and $4m_{H^\pm}$. From Fig.~\ref{K-factor} we can also see that the $k$ factor, i.e.~the relative shift induced by the NLO correction, rises from around 10\% and $m_{H^\pm}=100$\,GeV to 25\% at a charged Higgs mass close to threshold.

Our NLO calculation has been done for $m_b=\Gamma_t=0$ so far. This is not a viable approximation close to threshold as one can see from Fig.~\ref{Threshold} by considering the corresponding 4 cases. In fact, the width is only for $m_b\ne 0$ and $\Gamma_t\ne0$  a continuous function. Thus, we have to discuss how the effects finite values of $m_b$ and $\Gamma_t$ can be incorporated into our NLO result in a pragmatic way. First, we define two $k$ factors, $k^-$ below threshold and $k^+$ above threshold. $k^-$ is obtained from our NLO calculation with $m_b= 0$ and $\Gamma_t=0$ (see Fig.~\ref{K-factor}), while $k^+$ is taken from the on-shell result in the stable top limit including a non-zero bottom mass~\cite{Djouadi:1994gf}. Next, since the physical threshold is at $m_t+m_b$, it is a reasonable approximation to shift $k^-$ by $m_b$, i.e.~use $k^-(m_{H^{\pm}}-m_b)$, such that $m_H$ can take value up to $m_t+m_b$. Next, while $k^-$ is finite for $m_{H^\pm}\to m_t$, $k^+$ is divergent for $m_{H^\pm}\to m_t+m_b$ (from the right-handed side). This is not problematic since the width in the stable-top limit goes faster to zero for $m_{H^\pm}\to m_t+m_b$ than $k^+$ diverges. However, this means that for $m_{H^\pm}\to m_t+m_b$, $k^+$ can only be applied to a fraction of $\Gamma^{\rm LO}$ which is zero at $m_{H^\pm}= m_t+m_b$. Thus we define:
\begin{itemize} \item $m_{H^\pm}\leq m_t+m_b$:\newline
 \vspace{-5mm} \hspace{-5mm}    \begin{equation}
        \Gamma^{\rm NLO}(m_{H^\pm})=k^-(m_{H^\pm}-m_b)\Gamma^{\rm LO}_{m_b\ne 0,\Gamma_t\ne 0}(m_{H^\pm})\,.
    \end{equation}
 \item $m_{H^\pm}>m_t+m_b$:\newline
 \vspace{-5mm}  \hspace{-5mm}    \begin{align}
&\Gamma^{\rm NLO}(m_{H^\pm})=k^-(m_t)\Gamma^{\rm LO}_{m_b,\Gamma_t\ne 0}(m_t+m_b)\\&\qquad+k^+(m_{H^\pm})(\Gamma^{\rm LO}_{m_b,\Gamma_t\ne 0}(m_{H^\pm})-\Gamma^{\rm LO}_{m_b,\Gamma_t\ne 0}(m_t+m_b))\,.\nonumber
    \end{align}
\end{itemize}
Note that this fulfils the above criteria and gives a continuous function, covering the bulk of the effect of a non-zero $b$ mass and top width. Furthermore, as the slope of the $k$ factor is small, shifting its point of evaluation by $m_b$ induces a negligible uncertainty.

With this procedure at hand, we can now consider the phenomenological implications of our results. For this, we consider the $\Delta$SM and the type-I 2HDM. In both cases, the dominant branching ratios of $H^\pm$ are only a function of its mass, with the difference that for the triplet the $WZ$ decay mode is present. Concerning the latter, the threshold is close to the $tb$ one, making a consistent treatment of the latter necessary. The results are shown in Fig.~\ref{BRplot}, where the LO and NLO uncertainties are plotted, taking into account the experimental uncertainty in the top-quark pole mass ($m_t=172.5\pm0.33$ GeV~\cite{ATLAS:2024dxp}). To be more specific, we used $2\sigma$ for the experimental error and combined it with the theoretical one by scanning over the latter from $\mu=1/4 m_{H^\pm}$ to $\mu=4m_{H^\pm}$.

Importantly, the significant reduction of the scale uncertainty of the $H^\pm\to t^*b$ width leads to a reduced uncertainty of all branching ratios due to error propagation. Furthermore, the predicted branching ratios have important phenomenological consequences: It impacts the limits obtained from searches for $pp\to t\bar t$ with $t\to H^\pm b$ and $H^\pm \to t^*b$~\cite{Ashanujjaman:2026tts} and affects the significance of the global fit to the 152\,GeV candidate~\cite{Crivellin:2021ubm} in the $\Delta$SM~\cite{Ashanujjaman:2024pky,Crivellin:2024uhc}. In fact, since $k^->1$, an increase in the significance is expected, as one can see from the fit to the individual signal regions in Ref.~\cite{Ashanujjaman:2024pky,Crivellin:2024uhc} as a (relatively) bigger signal in the $\ell b$ channel is preferred~\cite{Banik:2024ftv}.
\medskip
\section{Conclusions}

In this letter, we calculated analytically, for the first time, both the LO width $H^\pm\to t^* b\to W b\bar b$ including non-zero values of $m_b$ and $\Gamma_t$, and the NLO QCD corrections (for $m_b=\Gamma_t=0$). 
Since our implementation of the optical theorem is based on a four-point forward-scattering amplitude with the $W$ boson kept as an external particle, we also obtain the NLO QCD corrections to the $W$-boson energy spectrum. To our knowledge, this is the first application of this approach to a two-loop process with four external legs and four mass scales.

The NLO corrections increase the width by about $10\%$ at $m_{H^\pm}=100$\,GeV and around $25\%$ close to the $tb$ threshold, while the renormalization-scale uncertainty is reduced from ${\cal O}(20\%)$ to the level of a few percent. We show the updated theory predictions for charged Higgs branching ratios in the type-I two-Higgs-doublet model and the real-Higgs-triplet model where our corrections are phenomenologically very relevant.

Our calculation demonstrates that, with modern computer-algebra tools and multi-loop techniques, fully analytic QCD corrections to processes of this kind can be obtained and expressed in a compact form. In fact, the techniques employed here are not specific to the charged Higgs decays and can, for example, be directly applied to heavy neutral Higgs boson decays into off-shell top quarks, i.e., $H/A\to t\bar t^*$~\cite{inpreparation}.

\begin{acknowledgements}
X.G.~thanks Ulrich Nierste for useful discussions on how to implement the optical-theorem approach to this calculation. Y.X.~thanks Stefano Di Vita and Pierpaolo Mastrolia for their helpful correspondence regarding the master integrals. A.C.~gratefully acknowledges support from a donation to UAB by Arnd Franz via the Sinngeber foundation. Y.X. was supported by the Deutsche Forschungsgemeinschaft (DFG, German Research Foundation) under grant 396021762 - TRR 257. X.G.~acknowledges the support of the Doctoral School ``Karlsruhe School of Elementary and Astroparticle Physics: Science and Technology.''
\end{acknowledgements}

\bibliography{refs}

\appendix

\onecolumngrid

\section{LO decay width including finite bottom-quark mass and top-quark width}
\label{appendLOwidth}

Near the threshold $m_{H^{\pm}}=m_t+m_b$, both the top-quark width and the bottom-quark mass matter. Since the finite top-quark width introduces a complex variable, the imaginary part of forward scattering amplitude does not directly corresponds to the differential decay width. We therefore take an alternative approach, by directly integrating the squared tree-level amplitude over the three-body phase space, with a Breit--Wigner top propagator and $m_b$ kept non-zero. The integration over the $b\bar b$ phase space at fixed $s$ contains only elementary functions: rational functions, logarithms, and inverse tangents. The challenge is integrating over $s$. Firstly, we eliminate the lograithmic and inverse tangent functions through integration by parts, so that the integrand only contains rational function of $s$ divided by the square root of a quartic polynomial.  Secondly, we remove the cubic part of the rational function in the integrand by subtracting terms whose integral vanishes. Then, we rewrite the remaining integrand as elliptic integrals, by applying the substitution $s=4m_b^2/(1-n\sin^2{\phi})$.
With $\kappa_b=m_b^2/m_{H^{\pm}}^2$ and $\kappa_\gamma=m_t\Gamma_t/m_{H^{\pm}}^2$, the LO decay width with complete kinematical dependence reads
\begin{equation}
\label{completewidth}
\begin{aligned}
\Gamma_{m_b,\Gamma_t\neq0}^{\text{LO}}~=~&
\frac{3y_R^2G_Fm_W^2m_{H^{\pm}}}{128\sqrt{2}\pi^3}\cdot
\frac{1}
{(1-\sqrt{\kappa_W})
\sqrt{(1+\sqrt{\kappa_W})^2-4\kappa_b}}
\\
&\times \Bigg\{
C_K K(m)+C_E E(m)+C_{\Pi}\Pi(n\mid m)+\operatorname{Re}\!\left[
C_{\Pi+}\Pi(\nu_+\mid m)+C_{\Pi-}\Pi(\nu_-\mid m)
\right]
\Bigg\}.
\end{aligned}
\end{equation}
Here, $K$, $E$ and $\Pi$ are the complete elliptic integrals of the first, second and third kind, defined as
\begin{equation}
 \begin{aligned}
K(x)&=\int_0^{\pi/2}\frac{d\phi}{\sqrt{1-x\sin^2\phi}},\qquad
E(x)=\int_0^{\pi/2}\sqrt{1-x\sin^2\phi}\,d\phi,\\
\Pi(x \mid y)&=\int_0^{\pi/2}\frac{d\phi}{(1-x\sin^2\phi)\sqrt{1-y\sin^2\phi}}.
\end{aligned}   
\end{equation}
The variables $m, n,$ and $\nu_{\pm}$ read
\begin{equation}
 m=\frac{(1+\sqrt{\kappa_W})^2 n}{(1+\sqrt{\kappa_W})^2-4\kappa_b},\qquad  n=1-\frac{4\kappa_b}{(1-\sqrt{\kappa_W})^2},\qquad \nu_{\pm}=\frac{nz_{\pm}}{z_{\pm}-4\kappa_b},
\end{equation}
where $z_\pm$ are the defined as:
\begin{equation}
    \begin{aligned}
     z_{\pm}={}&\frac{1}{2(\kappa_t+\mathrm i\kappa_\gamma)}\Big\{
-(\kappa_t-\kappa_b)^2+(\kappa_t+\kappa_b)(1+\kappa_W)-\kappa_W+\kappa_\gamma^2-\mathrm i\kappa_\gamma(2\kappa_t-2\kappa_b-1-\kappa_W)\\
&\pm\Big(
\Big[(\kappa_t-\kappa_b)^2-(\kappa_t+\kappa_b)(1+\kappa_W)+\kappa_W-\kappa_\gamma^2
+\mathrm i\kappa_\gamma(2\kappa_t-2\kappa_b-1-\kappa_W)\Big]^2\\
&-4(\kappa_t+\mathrm i\kappa_\gamma)\kappa_b(1-\kappa_W)^2\Big)^{1/2}
\Big\}.   
    \end{aligned}
\end{equation}

The coefficients $C_K, C_E, C_{\Pi}, C_{\Pi+},$ and $C_{\Pi-}$ are given by:
{\allowdisplaybreaks[4]
\begin{align}
C_K &=
\frac{10\kappa_t\kappa_b(1-\kappa_W)^2}{\kappa_W}
-\frac{8\kappa_t\kappa_b^2}
{\kappa_W(n-1)(\kappa_t^2+\kappa_\gamma^2)}
\Bigl\{
2\kappa_b^3+2\kappa_b^2(\kappa_W-1)
-2\kappa_b\bigl[2(\kappa_t^2+\kappa_\gamma^2)
+2\kappa_W^2+\kappa_W\bigr]
\notag\\
&\quad+
(\kappa_t^2+\kappa_\gamma^2)(4\kappa_t+\kappa_W-3)
+4\kappa_W^2
\Bigr\},
\notag\\
C_E &=
-\frac{8\kappa_t\kappa_b^2n}
{\kappa_W(m-n)(n-1)(\kappa_t^2+\kappa_\gamma^2)}
\Bigl\{
2\kappa_b^3+2\kappa_b^2(\kappa_W-1)
-2\kappa_b\bigl[2(\kappa_t^2+\kappa_\gamma^2)
+2\kappa_W^2+\kappa_W\bigr]
\notag\\
&\quad+
(\kappa_t^2+\kappa_\gamma^2)(4\kappa_t+\kappa_W-3)
+4\kappa_W^2
\Bigr\},
\notag\\
C_\Pi &=
\frac{4\kappa_t\kappa_b}
{\kappa_W(\kappa_t^2+\kappa_\gamma^2)^2}
\Bigl\{
4\kappa_t\kappa_b^5
-2\kappa_b^4\bigl[(\kappa_t^2+\kappa_\gamma^2)+4\kappa_t\bigr]
+2\kappa_b^3\bigl[
3(\kappa_t^2+\kappa_\gamma^2)(1+\kappa_W)
-6\kappa_t\kappa_W^2+2\kappa_t
\bigr]
\notag\\
&\quad+
4\kappa_b^2\bigl[
-(\kappa_t^2+\kappa_\gamma^2)^2
-(\kappa_t^2+\kappa_\gamma^2)(3\kappa_W^2+\kappa_W+2)
+2\kappa_t\kappa_W^3+6\kappa_t\kappa_W^2
\bigr]
-(\kappa_t^2+\kappa_\gamma^2)(4\kappa_W^3+2\kappa_W^2)
\notag\\
&\quad-
2\kappa_b\bigl[
(\kappa_t^2+\kappa_\gamma^2)^2(2\kappa_t+\kappa_W+1)
+(\kappa_t^2+\kappa_\gamma^2)(2\kappa_W^3-13\kappa_W^2+\kappa_W)
+8\kappa_t\kappa_W^3+6\kappa_t\kappa_W^2
\bigr]
\notag\\
&\quad-
2(\kappa_t^2+\kappa_\gamma^2)^3
+(\kappa_t^2+\kappa_\gamma^2)^2
\bigl[8\kappa_t^2+4\kappa_t\kappa_W-4\kappa_t
-5\kappa_W^2-2\kappa_W-1\bigr]
+8\kappa_t\kappa_W^3
\Bigr\}
\notag\\
&\quad-
\frac{16\kappa_t\kappa_b^2}
{\kappa_W(\kappa_t^2+\kappa_\gamma^2)}
\left[1+\frac{n^2-m}{2(m-n)(n-1)}\right]
\Bigl\{
2\kappa_b^3+2\kappa_b^2(\kappa_W-1)
-2\kappa_b\bigl[2(\kappa_t^2+\kappa_\gamma^2)
+2\kappa_W^2+\kappa_W\bigr]
\notag\\
&\qquad+
(\kappa_t^2+\kappa_\gamma^2)(4\kappa_t+\kappa_W-3)
+4\kappa_W^2
\Bigr\},
\notag\\
C_{\Pi\pm} &=
\frac{64\kappa_t\kappa_bz_\pm}
{\kappa_W(4\kappa_b-z_\pm)}
\Biggl[
\kappa_t-\kappa_b-\frac{1+\kappa_W}{2}
+\frac{z_\pm}{4}
+\frac{i}{4\kappa_\gamma}
\Bigl\{
-2\kappa_W(1+2\kappa_b)
+2(\kappa_t-\kappa_b)(1+\kappa_W)
\notag\\
&\qquad-
2(\kappa_t-\kappa_b)^2+2\kappa_\gamma^2
+(2\kappa_W-\kappa_t+\kappa_b)z_\pm
\Bigr\}
\Biggr]
\left(
\kappa_t-\kappa_b-\frac{1+\kappa_W}{2}
+i\kappa_\gamma+\frac{z_\pm}{2}
\right).
\label{eq:elliptic-coefficients}
\end{align}
}
For $m_{H^{\pm}}<m_t+m_b$, Eq.~\eqref{completewidth} reduces to Eq.~\eqref{BrLO} in the limit $m_b,\Gamma_t\to 0$.

\section{Imaginary part of the two-loop forward scattering amplitude}
\label{analyticexpressions2}
In this appendix, we present the explicit expressions for $\operatorname{Im}\mathcal{A}^{(2)}_{\text{ren}}(H^+W^-\to H^+W^-)$, the imaginary part of the renormalized two-loop amplitude. 
It can be decomposed as
\begin{equation}
\operatorname{Im}\mathcal{A}^{(2)}_{\text{ren}}(H^+W^-\to H^+W^-)~=~\frac{\alpha_sy_R^2G_Fm_W^2}{4\sqrt{2}\pi^2}\left(\sum_{i=1}^{7}r_i\,I_i^{\text{even}}+ \sum_{j=8}^{16}\frac{r_j}{\sqrt{\lambda}}I_j^{\text{odd}}\right),
\label{eq:F}
\end{equation}
Here, $r_i$ are rational prefactors and $I_i^{\mathrm{even}}$ and $I_i^{\mathrm{odd}}$ are the MPL combinations. 
The rational prefactors are given by
{\small
\begin{align}
r_1 &=
\frac{m_t^2}{m_W^2}\Biggl\{
-\frac{16m_W^2}{\lambda^2}
\Bigl[m_t^2(m_{H^{\pm}}^2-m_W^2)^2
-s(m_{H^{\pm}}^2m_t^2+m_{H^{\pm}}^2m_W^2+m_t^2m_W^2+m_t^4)\Bigr]
\notag\\
&\quad
-\frac{4}{\lambda}
\Bigl[m_{H^{\pm}}^2(m_t^2-m_W^2)-s(m_t^2+4m_W^2)
-3m_t^2m_W^2-m_t^4\Bigr]+2
\Biggr\},
\qquad
r_2 = \frac{m_t^2}{m_W^2}
\left(-\frac{2m_W^2}{m_{H^{\pm}}^2}+\frac{4sm_W^2}{K}-2\right),
\notag\\
r_3 &=
\frac{m_t^2}{m_W^2}\left[
-\frac{m_t^2[3s(m_{H^{\pm}}^2+m_W^2)+4m_{H^{\pm}}^2m_W^2]}{sm_{H^{\pm}}^2m_W^2}
-\frac{4m_W^2(m_{H^{\pm}}^2-5s)}{sm_t^2}
+\frac{s(9m_{H^{\pm}}^2+5m_W^2)+4m_{H^{\pm}}^2(m_{H^{\pm}}^2+m_W^2)}{sm_{H^{\pm}}^2}
-\frac{14sm_W^2}{K}
\right],
\notag\\
r_4 &=
\frac{m_t^2}{m_W^2}\Biggl\{
-\frac{12m_W^2(m_t^2-m_{H^{\pm}}^2)(m_t^2-m_W^2)(m_t^4-m_{H^{\pm}}^2m_W^2)}
{K^2m_t^2}
+\frac{16sm_W^2}{\lambda}
+22-\frac{40m_W^2}{m_t^2}
\notag\\
&\quad
+\frac{2[m_{H^{\pm}}^2m_W^2(14m_W^2-23m_t^2)
+26m_t^4m_W^2-20m_t^2m_W^4+3m_t^6]}{Km_t^2}
\notag\\
&\quad
-\frac{6[m_t^2(2m_t^2-m_{H^{\pm}}^2-m_W^2+s)-4sm_W^2]}{K}
-\frac{12sm_t^2m_W^2(2m_t^2-m_{H^{\pm}}^2-m_W^2+s)}{K^2}
\Biggr\},
\notag\\
r_5 &=
\frac{m_t^2}{m_W^2}\Biggl[
\frac{2(m_t^2-m_{H^{\pm}}^2)(m_t^2-m_W^2)(2m_t^2-17m_W^2)}{Km_t^2}
+\frac{8(m_t^2-m_W^2)(s-m_{H^{\pm}}^2+m_W^2)}{\lambda}
\notag\\
&\quad
+\frac{4(m_t^2-m_{H^{\pm}}^2)(m_t^2-m_W^2)}{sm_t^2}
+\frac{2(m_t^2-m_W^2)(3m_t^2-7m_W^2)}{m_t^2m_W^2}
\Biggr],
\notag\\
r_6 &=
\frac{m_t^2(m_{H^{\pm}}^2-m_t^2)}{m_W^2}\left[
\frac{2m_W^2(11m_{H^{\pm}}^2+4m_t^2)(m_t^2-m_W^2)}{Km_{H^{\pm}}^2m_t^2}
-\frac{8m_W^2(m_{H^{\pm}}^2-m_W^2+s)}{\lambda m_{H^{\pm}}^2}
-\frac{2(m_t^2-m_W^2)(2m_{H^{\pm}}^2+s)}{sm_{H^{\pm}}^2m_t^2}
\right],
\notag\\
r_7 &=
\frac{m_t^2}{m_W^2}\left[
\frac{32sm_W^2[m_t^2(s-m_{H^{\pm}}^2-m_W^2)+m_t^4+m_{H^{\pm}}^2m_W^2]}{K^2}
+\frac{4[m_t^2(m_t^2-m_{H^{\pm}}^2-m_W^2+s)+m_{H^{\pm}}^2m_W^2-9sm_W^2]}{K}
-14
\right],
\notag\\
r_8 &=
\frac{2m_t^2}{m_W^2}(m_{H^{\pm}}^2-2m_t^2+m_W^2-s),
\qquad
r_9 = -\frac{8m_t^2}{m_W^2}(m_{H^{\pm}}^2-m_W^2-s),
\notag\\
r_{10} &=
\frac{m_t^2}{m_W^2}\Biggl\{
-\frac{8m_W^2(m_t^2-m_{H^{\pm}}^2)(m_t^2-m_W^2)(m_t^4-m_{H^{\pm}}^2m_W^2)}{Km_t^4}
-\frac{2s(17m_{H^{\pm}}^2m_t^2-12m_{H^{\pm}}^2m_W^2+2m_t^2m_W^2)}{m_{H^{\pm}}^2m_t^2}
\notag\\
&\quad
+\frac{2}{m_{H^{\pm}}^2m_t^2}\Bigl[
m_{H^{\pm}}^4(17m_t^2-6m_W^2)
+m_{H^{\pm}}^2(19m_t^2m_W^2-34m_t^4-4m_W^4)+2m_t^2m_W^4
\Bigr]
+12(3m_t^2-m_{H^{\pm}}^2-m_W^2+s)
\Biggr\},
\notag\\
r_{11} &=
\frac{m_t^2}{m_W^2}\Biggl\{
\bigl[(m_t^2-m_W^2)^2-sm_W^2\bigr]
\left[
\frac{8(m_{H^{\pm}}^2-m_W^2-s)}{\lambda}
-\frac{12sm_W^2}{K(m_t^2-m_W^2)}
\right]
-\frac{2m_W^2(m_W^2-s)}{m_{H^{\pm}}^2}
\notag\\
&\quad
-\frac{m_{H^{\pm}}^2(11m_t^4-6m_t^2m_W^2+4m_W^4)}{m_t^4}
+\frac{s(7m_t^4-15m_t^2m_W^2-4m_W^4)
+m_t^2(12m_t^4-13m_t^2m_W^2+m_W^4)}{m_t^2(m_t^2-m_W^2)}
\Biggr\},
\notag\\
r_{12} &=
\frac{m_t^2(m_t^2-m_{H^{\pm}}^2)}{m_W^2}\Biggl[
\frac{8m_W^2(m_t^2-m_W^2)(m_t^4-m_{H^{\pm}}^2m_W^2)}{Km_t^4}
+\frac{8m_W^2[(m_{H^{\pm}}^2-m_t^2)(m_{H^{\pm}}^2-m_W^2)-s(m_{H^{\pm}}^2+m_t^2)]}
{\lambda m_{H^{\pm}}^2}
\notag\\
&\quad
+\frac{4sm_W^2}{m_{H^{\pm}}^2m_t^2}
+\frac{2[m_{H^{\pm}}^2(3m_t^4-3m_t^2m_W^2-2m_W^4)
+2m_t^2(m_t^4-2m_t^2m_W^2-m_W^4)]}{m_{H^{\pm}}^2m_t^4}
\Biggr],
\notag\\
r_{13} &=
\frac{m_t^2(m_t^2-m_W^2)}{m_W^2}\Biggl[
\frac{8m_W^2(m_t^2-m_{H^{\pm}}^2)(m_t^4-m_{H^{\pm}}^2m_W^2)}{Km_t^4}
-\frac{8[(m_W^2-m_{H^{\pm}}^2)(m_t^2-m_W^2)+s(m_t^2+m_W^2)]}{\lambda}
\notag\\
&\quad
+\frac{2[m_t^4-m_{H^{\pm}}^2(m_t^2+2m_W^2)-4m_t^2m_W^2]}{m_t^4}
+\frac{4s}{m_t^2}
\Biggr],
\notag\\
r_{14} &=
\frac{m_t^2}{m_W^2}\Biggl[
\frac{8sm_W^2(m_{H^{\pm}}^2-2m_t^2+m_W^2-s)}{\lambda}
-\frac{2m_{H^{\pm}}^2(7m_t^2-4m_W^2)}{m_t^2}
+\frac{8sm_W^2[(m_t^2-m_W^2)^2-sm_W^2]}{K(m_t^2-m_W^2)}
\notag\\
&\quad
+\frac{2[s(9m_t^4-17m_t^2m_W^2+12m_W^4)
+m_t^2(16m_t^4-25m_t^2m_W^2+9m_W^4)]}{m_t^2(m_t^2-m_W^2)}
-12(3m_t^2-m_{H^{\pm}}^2-m_W^2+s)
\Biggr],
\notag\\
r_{15} &=
\frac{m_t^2}{m_W^2}\Biggl[
22m_{H^{\pm}}^2+\frac{16sm_W^2(m_{H^{\pm}}^2-2m_t^2+m_W^2-s)}{\lambda}
+\frac{8sm_W^2[(m_t^2-m_W^2)^2-sm_W^2]}{K(m_t^2-m_W^2)}
\notag\\
&\quad
-\frac{2[s(11m_t^2-15m_W^2)+28m_t^4-39m_t^2m_W^2+11m_W^4]}
{m_t^2-m_W^2}
+12(3m_t^2-m_{H^{\pm}}^2-m_W^2+s)
\Biggr],
\notag\\
r_{16} &=
\frac{m_t^2}{m_W^2}\Biggl\{
\frac{12m_W^2(m_t^2-m_{H^{\pm}}^2)(m_t^2-m_W^2)(m_t^4-m_{H^{\pm}}^2m_W^2)^2}
{K^2m_t^4}
+\frac{s[m_{H^{\pm}}^2(3m_t^4-m_t^2m_W^2+22m_W^4)+m_t^2m_W^2(3m_t^2-5m_W^2)]}
{m_{H^{\pm}}^2m_t^2m_W^2}
\notag\\
&\quad
-\frac{2}{Km_t^4}\Bigl[
m_{H^{\pm}}^4m_W^4(10m_t^2-m_W^2)
+m_{H^{\pm}}^2m_t^2m_W^2(7m_W^4-25m_t^4)
+m_t^6(3m_t^4+25m_t^2m_W^2-19m_W^4)
\Bigr]
\notag\\
&\quad
-\frac{1}{m_{H^{\pm}}^2m_t^4m_W^2}\Bigl[
m_{H^{\pm}}^4(3m_t^6-6m_t^4m_W^2-6m_t^2m_W^4+14m_W^6)
-m_{H^{\pm}}^2m_t^4m_W^2(2m_t^2+29m_W^2)
+m_t^4m_W^4(3m_t^2-5m_W^2)
\Bigr]
\notag\\
&\quad
+12m_t^2+4(m_{H^{\pm}}^2+m_W^2-s)
+\frac{6m_t^2\lambda+24sm_W^2(m_{H^{\pm}}^2+m_W^2-s-m_t^2)}{K}
+\frac{12sm_t^2m_W^2\lambda}{K^2}
\Biggr\}.
\label{eq:rational-prefactors}
\end{align}
}Here, $K=(m_t^2-m_{H^{\pm}}^2)(m_t^2-m_W^2)+m_t^2\,s$ and $\lambda$ is the Källén function defined in the main text. 
The even and odd MPL combinations are given by:
{\small
\begin{equation}
\begin{aligned}
I_1^{\mathrm{even}} &=
\bigl[\log(1-u/w_2)-\log(1-u/w_3)\bigr]
\Bigl[-G(0,w_2;u)+G(0,w_3;u)-G(w_2,w_1;u)-G(w_2,w_4;u)
\\
&\qquad
+G(w_3,w_1;u)+G(w_3,w_4;u)\Bigr]
+\log(-u)\bigl[\log(1-u/w_2)-\log(1-u/w_3)\bigr]^2,
\\
I_2^{\mathrm{even}} &=
G(w_2,w_1;u)+G(w_2,w_4;u)+G(w_3,w_1;u)+G(w_3,w_4;u)
-\log^2(1-u/w_2)-\log^2(1-u/w_3),
\\
I_3^{\mathrm{even}} &=
\log(1-u/w_2)+\log(1-u/w_3),
\qquad
I_4^{\mathrm{even}} = \log(-u),
\\
I_5^{\mathrm{even}} &= \log(1-u/w_4),
\qquad
I_6^{\mathrm{even}} = \log(1-u/w_1),
\qquad
I_7^{\mathrm{even}} = 1.
\end{aligned}
\label{eq:even-MPL-combinations}
\end{equation}
}
and
{\small
\begin{align}
I_8^{\mathrm{odd}} &=
-G(0,w_1,w_2;u)+G(0,w_1,w_3;u)
-G(0,w_2,w_1;u)-2G(0,w_2,w_2;u)-G(0,w_2,w_4;u)
\notag\\
&\quad
+G(0,w_3,w_1;u)+2G(0,w_3,w_3;u)+G(0,w_3,w_4;u)
-G(0,w_4,w_2;u)+G(0,w_4,w_3;u)
\notag\\
&\quad
+\bigl[\log(1-u/w_2)+\log(1-u/w_3)\bigr]
\bigl[G(0,w_2;u)-G(0,w_3;u)\bigr]
\notag\\
&\quad
-\bigl[\log(1-u/w_2)-\log(1-u/w_3)\bigr]
\bigl[G(w_2,w_1;u)+G(w_2,w_4;u)+G(w_3,w_1;u)+G(w_3,w_4;u)\bigr]
\notag\\
&\quad
+\frac{2}{3}\bigl[\log^3(1-u/w_2)-\log^3(1-u/w_3)\bigr],
\notag\\
I_9^{\mathrm{odd}} &=
\frac{1}{2}\Bigl[
-G(0,w_1,w_2;u)+G(0,w_1,w_3;u)
-G(0,w_2,w_1;u)+2G(0,w_2,w_2;u)-G(0,w_2,w_4;u)
\notag\\
&\qquad
+G(0,w_3,w_1;u)-2G(0,w_3,w_3;u)+G(0,w_3,w_4;u)
-G(0,w_4,w_2;u)+G(0,w_4,w_3;u)
\Bigr],
\notag\\
I_{10}^{\mathrm{odd}} &=
\frac{1}{2}\bigl[\log^2(1-u/w_2)-\log^2(1-u/w_3)\bigr],
\notag\\
I_{11}^{\mathrm{odd}} &=
-G(w_2,w_1;u)+G(w_2,w_4;u)+G(w_3,w_1;u)-G(w_3,w_4;u),
\notag\\
I_{12}^{\mathrm{odd}} &=
\log(1-u/w_1)\bigl[\log(1-u/w_2)-\log(1-u/w_3)\bigr],
\notag\\
I_{13}^{\mathrm{odd}} &=
G(w_2,w_1;u)-G(w_2,w_4;u)-G(w_3,w_1;u)+G(w_3,w_4;u)
+\log(1-u/w_4)\bigl[\log(1-u/w_2)-\log(1-u/w_3)\bigr],
\notag\\
I_{14}^{\mathrm{odd}} &=
G(0,w_2;u)-G(0,w_3;u),
\notag\\
I_{15}^{\mathrm{odd}} &=
-G(0,w_2;u)+G(0,w_3;u)-G(w_2,w_1;u)+G(w_3,w_1;u)
+\log(-u)\bigl[\log(1-u/w_2)-\log(1-u/w_3)\bigr],
\notag\\
I_{16}^{\mathrm{odd}} &=
\log(1-u/w_2)-\log(1-u/w_3).
\label{eq:odd-MPL-combinations}
\end{align}
}
Here, the MPLs are evaluated at $u$, and their nonzero letters are $w_1,\ldots,w_4$, with
\begin{equation}
    u=-\frac{s}{m_t^2}, \quad w_1=-\frac{s}{m_{H^{\pm}}^2}, \quad w_2=\frac{2s}{s-m_{H^{\pm}}^2-m_W^2+\sqrt\lambda}, \quad w_3=\frac{2s}{s-m_{H^{\pm}}^2-m_W^2-\sqrt\lambda}, \quad w_4=-\frac{s}{m_W^2}.
\end{equation}
Note that in Eq.~\eqref{eq:F} we omitted the explicit $\mu$ dependence, which cancels with the implicit $\mu$ dependence from the $\alpha_s$ corrections to $y_R$.

\section{Complete analytic expressions for NLO QCD correction}
\label{analyticexpressions}
The expressions for the total NLO decay width can be decomposed as
\begin{equation}
\Gamma_{H^+}^{\alpha_s}=
-\frac{4\sqrt{2}\alpha_s y_R^2G_Fm_W^2m_{H^{\pm}}}{\pi^4}~
\sum_{i=1}^{16}\mathcal{R}_i\,\mathcal{P}_i.
\label{eq:Gfin}
\end{equation}
Here, $\mathcal{R}_i$ are rational functions of $\kappa_t$ and $\kappa_W$, and each $\mathcal{P}_i$ is a combination of MPLs depending on $\kappa_t$. The transcendental weights of the $\mathcal{P}_i$ are at most four. Again, in Eq.~\eqref{eq:Gfin} we omitted the explicit $\mu$ dependence. 
Thus $y_R$ in Eq.~\eqref{completewidth} should be evaluated at $\mu=m_H$, modulo scheme-dependent higher-order $\alpha_s$ corrections.

The explicit expressions for
the coefficients $\mathcal{R}_i$ are given by
{\small
\begin{align}
\mathcal R_1 &=
\frac{(\kappa_W-1)
\bigl[74\kappa_t^3+(187\kappa_W-45)\kappa_t^2
-(24\kappa_W^2+9\kappa_W)\kappa_t+52\kappa_W^2\bigr]}
{1024\kappa_t\kappa_W},
\notag\\
\mathcal R_2 &=
\frac{20\kappa_t^2-16\kappa_t+1}{256}
-\frac{(10\kappa_t^2-13\kappa_t-7)\kappa_W^2}{128\kappa_t^2}
+\frac{(154\kappa_t^2-78\kappa_t-3)\kappa_W}{512\kappa_t},
\notag\\
\mathcal R_3 &=
-\frac{(\kappa_W-1)
\bigl[20\kappa_t^3+(77\kappa_W-11)\kappa_t^2
-(20\kappa_W^2+12\kappa_W)\kappa_t+32\kappa_W^2\bigr]}
{512\kappa_t\kappa_W},
\notag\\
\mathcal R_4 &=
\frac{\kappa_t-\kappa_W}{1024\kappa_t^2\kappa_W}
\Bigl[
34\kappa_t^4+(12\kappa_W-12)\kappa_t^3
+(40\kappa_W^2-68\kappa_W+7)\kappa_t^2
+(49\kappa_W-76\kappa_W^2)\kappa_t+28\kappa_W^2
\Bigr],
\notag\\
\mathcal R_5 &=
\frac{\kappa_W-1}{1024\kappa_t\kappa_W}
\Bigl[
8\kappa_t^4-(46+20\kappa_W)\kappa_t^3
+(9+89\kappa_W-8\kappa_W^2)\kappa_t^2
-(48\kappa_W^2+62\kappa_W)\kappa_t+64\kappa_W^2
\Bigr],
\notag\\
\mathcal R_6 &=
\frac{3\kappa_t}{256}
+\frac{(5\kappa_t-4)\kappa_W^2}{384\kappa_t^2}
+\frac{(\kappa_t^2+5\kappa_t+2)\kappa_W}{192\kappa_t}, \quad 
\mathcal R_7 =
\frac{(\kappa_t-1)
\bigl[18\kappa_t^3+27\kappa_t^2\kappa_W
+(7\kappa_W-4\kappa_W^2)\kappa_t-4\kappa_W^2\bigr]}
{256\kappa_t^2},
\notag\\
\mathcal R_8 &=
\frac{3\kappa_t^2(\kappa_W+1)}{256\kappa_W}
-\frac{\kappa_t(2\kappa_W+1)}{128\kappa_W}
+\frac{\kappa_W}{512\kappa_t}
+\frac{\kappa_W^2}{128\kappa_t^2}
+\frac{1-5\kappa_W-2\kappa_W^2}{256},
\notag\\
\mathcal R_9 &=
-\frac{(\kappa_t-1)(\kappa_t-\kappa_W)
\bigl[29\kappa_t^3-(11\kappa_W+3)\kappa_t^2
-27\kappa_t\kappa_W+12\kappa_W^2\bigr]}
{512\kappa_t^2\kappa_W},
\notag\\
\mathcal R_{10} &=
-\frac{(\kappa_t-1)(\kappa_t-\kappa_W)
\bigl[2\kappa_t^4+2\kappa_t^3
+(1-5\kappa_W)\kappa_t^2-6\kappa_t\kappa_W+6\kappa_W^2\bigr]}
{128\kappa_t^2\kappa_W},
\notag\\
\mathcal R_{11} &=
\frac{(\kappa_t-1)(\kappa_t-\kappa_W)
\bigl[10\kappa_t^3+(33\kappa_W-3)\kappa_t^2
-(2\kappa_W^2+4\kappa_W)\kappa_t-8\kappa_W^2\bigr]}
{256\kappa_t^2\kappa_W},
\notag\\
\mathcal R_{12} &=
\frac{(\kappa_t-\kappa_W)
\bigl[(10+8\kappa_W)\kappa_t^3+(28\kappa_W-5)\kappa_t^2
+(20\kappa_W^2+7\kappa_W)\kappa_t-16\kappa_W^2\bigr]}
{256\kappa_t^2\kappa_W},
\notag\\
\mathcal R_{13} &=
\frac{(\kappa_t-\kappa_W)
\bigl[11\kappa_t^4+(4+19\kappa_W)\kappa_t^3
+(20\kappa_W-1)\kappa_t^2
+(4\kappa_W^2-\kappa_W)\kappa_t-4\kappa_W^2\bigr]}
{256\kappa_t^2\kappa_W},
\notag\\
\mathcal R_{14} &=
-\frac{\kappa_t(\kappa_t^2+3\kappa_t-1)}{192}
-\frac{7\kappa_t^3}{768\kappa_W}
+\frac{(16\kappa_t+3)\kappa_W}{768\kappa_t}
+\frac{(\kappa_t-1)\kappa_W^2}{192\kappa_t^2},
\notag\\
\mathcal R_{15} &=
\frac{(\kappa_t-\kappa_W)(7\kappa_t^2+11\kappa_t\kappa_W+8\kappa_W)}
{128\kappa_W},
\qquad
\mathcal R_{16} =
-\frac{\kappa_t(\kappa_t^2+4\kappa_t\kappa_W+4\kappa_W^2+4\kappa_W)}
{192\kappa_W}.
\label{eq:integrated-prefactors}
\end{align}
}

The MPL combinations are given by
{\small
\begin{align}
\mathcal P_1 &= 1,
\qquad
\mathcal P_2 = \frac{1}{2}\log\kappa_W,
\qquad
\mathcal P_3 = 2\log(1-\kappa_W)-\log\kappa_t,
\notag\\
\mathcal P_4 &=
-\log\bigl[(\kappa_t-1)/(\kappa_t-\kappa_W)\bigr],
\qquad
\mathcal P_5 = \log(1-\kappa_t^{-1}),
\qquad
\mathcal P_6 =
-6\operatorname{Li}_2(\kappa_W)-3\log\kappa_t\log\kappa_W+\pi^2,
\notag\\
\mathcal P_7 &=
\frac{1}{2}\log(1-\kappa_t^{-1})\log\kappa_W,
\qquad
\mathcal P_{8} =
G(0,1;\kappa_t^{-1})-G(0,\kappa_W^{-1};\kappa_t^{-1}),
\notag\\
\mathcal P_{9} &=
\frac{1}{2}\bigl[\log^2(1-\kappa_W/\kappa_t)-\log^2(1-\kappa_t^{-1})\bigr],
\qquad
\mathcal P_{10} =
\frac{1}{2}\log(1-\kappa_t^{-1})\log\bigl[(\kappa_t-1)/(\kappa_t-\kappa_W)\bigr],
\notag\\
\mathcal P_{11} &=
G(1,0;\kappa_t^{-1})-G(\kappa_W^{-1},0;\kappa_t^{-1})
+G(\kappa_W^{-1},1;\kappa_t^{-1})-G(1,\kappa_W^{-1};\kappa_t^{-1})
\notag\\
&\quad
+2\log(1-\kappa_W)\log\bigl[(\kappa_t-1)/(\kappa_t-\kappa_W)\bigr]
+\log\kappa_W\log(1-\kappa_W/\kappa_t),
\notag\\
\mathcal P_{12} &=
\frac{1}{2}\log\kappa_W\log(1-\kappa_W/\kappa_t),
\notag\\
\mathcal P_{13} &=
-G(1,0,1;\kappa_t^{-1})+G(1,1,0;\kappa_t^{-1})
+G(0,1,\kappa_W^{-1};\kappa_t^{-1})
+G(0,\kappa_W^{-1},1;\kappa_t^{-1})
-2G(0,\kappa_W^{-1},\kappa_W^{-1};\kappa_t^{-1})
\notag\\
&\quad
+G(1,0,\kappa_W^{-1};\kappa_t^{-1})
-2G(1,1,\kappa_W^{-1};\kappa_t^{-1})
-G(1,\kappa_W^{-1},0;\kappa_t^{-1})
+2G(1,\kappa_W^{-1},\kappa_W^{-1};\kappa_t^{-1})
\notag\\
&\quad
-G(\kappa_W^{-1},0,1;\kappa_t^{-1})
+G(\kappa_W^{-1},0,\kappa_W^{-1};\kappa_t^{-1})
-G(\kappa_W^{-1},1,0;\kappa_t^{-1})
+2G(\kappa_W^{-1},1,1;\kappa_t^{-1})
\notag\\
&\quad
+G(\kappa_W^{-1},\kappa_W^{-1},0;\kappa_t^{-1})
-2G(\kappa_W^{-1},\kappa_W^{-1},1;\kappa_t^{-1})
-\log\kappa_W\,G(\kappa_W^{-1},\kappa_W^{-1};\kappa_t^{-1})
\notag\\
&\quad
+2\log(1-\kappa_W)
\bigl[G(1,1;\kappa_t^{-1})-G(1,\kappa_W^{-1};\kappa_t^{-1})
-G(\kappa_W^{-1},1;\kappa_t^{-1})
+G(\kappa_W^{-1},\kappa_W^{-1};\kappa_t^{-1})\bigr],
\notag\\
\mathcal P_{14} &=
-6G(0,1,1;\kappa_t^{-1})+6G(1,1,0;\kappa_t^{-1})
+3G(0,1,\kappa_W^{-1};\kappa_t^{-1})
+3G(0,\kappa_W^{-1},1;\kappa_t^{-1})
-12G(1,1,\kappa_W^{-1};\kappa_t^{-1})
\notag\\
&\quad
-6G(1,\kappa_W^{-1},0;\kappa_t^{-1})
+12G(1,\kappa_W^{-1},\kappa_W^{-1};\kappa_t^{-1})
+6\Bigl[-G(-\kappa_W^{-1/2},1,0;\kappa_t^{-1})
+G(-\kappa_W^{-1/2},1,1;\kappa_t^{-1})
\notag\\
&\qquad
+G(-\kappa_W^{-1/2},1,\kappa_W^{-1};\kappa_t^{-1})
+G(-\kappa_W^{-1/2},\kappa_W^{-1},0;\kappa_t^{-1})
-G(-\kappa_W^{-1/2},\kappa_W^{-1},1;\kappa_t^{-1})
\notag\\
&\qquad
-G(-\kappa_W^{-1/2},\kappa_W^{-1},\kappa_W^{-1};\kappa_t^{-1})
-G(\kappa_W^{-1/2},1,0;\kappa_t^{-1})
+G(\kappa_W^{-1/2},1,1;\kappa_t^{-1})
\notag\\
&\qquad
+G(\kappa_W^{-1/2},1,\kappa_W^{-1};\kappa_t^{-1})
+G(\kappa_W^{-1/2},\kappa_W^{-1},0;\kappa_t^{-1})
-G(\kappa_W^{-1/2},\kappa_W^{-1},1;\kappa_t^{-1})
-G(\kappa_W^{-1/2},\kappa_W^{-1},\kappa_W^{-1};\kappa_t^{-1})\Bigr]
\notag\\
&\quad
+3\log\kappa_W
\Bigl[G(1,\kappa_W^{-1};\kappa_t^{-1})
-G(-\kappa_W^{-1/2},0;\kappa_t^{-1})
+G(-\kappa_W^{-1/2},1;\kappa_t^{-1})
-G(-\kappa_W^{-1/2},\kappa_W^{-1};\kappa_t^{-1})
\notag\\
&\qquad
-G(\kappa_W^{-1/2},0;\kappa_t^{-1})
+G(\kappa_W^{-1/2},1;\kappa_t^{-1})
-G(\kappa_W^{-1/2},\kappa_W^{-1};\kappa_t^{-1})\Bigr]
\notag\\
&\quad
+12\log(1-\kappa_W)
\Bigl[G(1,1;\kappa_t^{-1})-G(1,\kappa_W^{-1};\kappa_t^{-1})
-G(-\kappa_W^{-1/2},1;\kappa_t^{-1})
+G(-\kappa_W^{-1/2},\kappa_W^{-1};\kappa_t^{-1})
\notag\\
&\qquad
-G(\kappa_W^{-1/2},1;\kappa_t^{-1})
+G(\kappa_W^{-1/2},\kappa_W^{-1};\kappa_t^{-1})\Bigr]
+\bigl[6\operatorname{Li}_2(\kappa_W)-\pi^2\bigr]
\bigl[\log(1-\sqrt{\kappa_W}/\kappa_t)
+\log(1+\sqrt{\kappa_W}/\kappa_t)\bigr],
\notag\\
\mathcal P_{15} &=
-G(0,1,1;\kappa_t^{-1})+G(1,0,1;\kappa_t^{-1})
+G(0,\kappa_W^{-1},\kappa_W^{-1};\kappa_t^{-1})
-G(1,0,\kappa_W^{-1};\kappa_t^{-1})
\notag\\
&\quad
+G(\kappa_W^{-1},0,1;\kappa_t^{-1})
-G(\kappa_W^{-1},0,\kappa_W^{-1};\kappa_t^{-1})
+\frac{1}{2}\log\kappa_W
\bigl[G(1,\kappa_W^{-1};\kappa_t^{-1})
+G(\kappa_W^{-1},1;\kappa_t^{-1})\bigr],
\notag\\
\mathcal P_{16} &=
3\Bigl[
-G(0,0,1,1;\kappa_t^{-1})
+G(0,0,\kappa_W^{-1},\kappa_W^{-1};\kappa_t^{-1})
+G(0,1,1,0;\kappa_t^{-1})
\notag\\
&\qquad
-2G(0,1,1,\kappa_W^{-1};\kappa_t^{-1})
-G(0,1,\kappa_W^{-1},0;\kappa_t^{-1})
+2G(0,1,\kappa_W^{-1},\kappa_W^{-1};\kappa_t^{-1})
\notag\\
&\qquad
+G(0,\kappa_W^{-1},1,0;\kappa_t^{-1})
-2G(0,\kappa_W^{-1},1,1;\kappa_t^{-1})
-G(0,\kappa_W^{-1},\kappa_W^{-1},0;\kappa_t^{-1})
+2G(0,\kappa_W^{-1},\kappa_W^{-1},1;\kappa_t^{-1})
\Bigr]
\notag\\
&\quad
+6\Bigl[
-G(0,-\kappa_W^{-1/2},1,0;\kappa_t^{-1})
+G(0,-\kappa_W^{-1/2},1,1;\kappa_t^{-1})
+G(0,-\kappa_W^{-1/2},1,\kappa_W^{-1};\kappa_t^{-1})
\notag\\
&\qquad
+G(0,-\kappa_W^{-1/2},\kappa_W^{-1},0;\kappa_t^{-1})
-G(0,-\kappa_W^{-1/2},\kappa_W^{-1},1;\kappa_t^{-1})
-G(0,-\kappa_W^{-1/2},\kappa_W^{-1},\kappa_W^{-1};\kappa_t^{-1})
\notag\\
&\qquad
-G(0,\kappa_W^{-1/2},1,0;\kappa_t^{-1})
+G(0,\kappa_W^{-1/2},1,1;\kappa_t^{-1})
+G(0,\kappa_W^{-1/2},1,\kappa_W^{-1};\kappa_t^{-1})
\notag\\
&\qquad
+G(0,\kappa_W^{-1/2},\kappa_W^{-1},0;\kappa_t^{-1})
-G(0,\kappa_W^{-1/2},\kappa_W^{-1},1;\kappa_t^{-1})
-G(0,\kappa_W^{-1/2},\kappa_W^{-1},\kappa_W^{-1};\kappa_t^{-1})
\Bigr]
\notag\\
&\quad
+6\log(1-\kappa_W)
\Bigl[
G(0,1,1;\kappa_t^{-1})
-G(0,1,\kappa_W^{-1};\kappa_t^{-1})
+G(0,\kappa_W^{-1},1;\kappa_t^{-1})
-G(0,\kappa_W^{-1},\kappa_W^{-1};\kappa_t^{-1})
\Bigr]
\notag\\
&\quad
+\frac{3}{2}\log\kappa_W
\Bigl[
G(0,1,\kappa_W^{-1};\kappa_t^{-1})
-G(0,\kappa_W^{-1},1;\kappa_t^{-1})
+2G(0,\kappa_W^{-1},\kappa_W^{-1};\kappa_t^{-1})
\Bigr]
\notag\\
&\quad
-3\log\kappa_W
\Bigl[
G(0,-\kappa_W^{-1/2},0;\kappa_t^{-1})
+G(0,\kappa_W^{-1/2},0;\kappa_t^{-1})
\Bigr]
\notag\\
&\quad
+\bigl[3\log\kappa_W-12\log(1-\kappa_W)\bigr]
\Bigl[
G(0,-\kappa_W^{-1/2},1;\kappa_t^{-1})
-G(0,-\kappa_W^{-1/2},\kappa_W^{-1};\kappa_t^{-1})
\notag\\
&\qquad
+G(0,\kappa_W^{-1/2},1;\kappa_t^{-1})
-G(0,\kappa_W^{-1/2},\kappa_W^{-1};\kappa_t^{-1})
\Bigr]
+\bigl[6\operatorname{Li}_2(\kappa_W)-\pi^2\bigr]
\Bigl[
G(0,-\kappa_W^{-1/2};\kappa_t^{-1})
+G(0,\kappa_W^{-1/2};\kappa_t^{-1})
\Bigr].
\label{eq:integrated-MPL-combinations}
\end{align}
}Each $\mathcal{P}_i$ is a linear combination of MPLs $G(a_1,\ldots,a_n;\kappa_t^{-1})$ multiplied by one of the factors $1$, $\pi^2$, $\log\kappa_W$, $\log(1-\kappa_W)$, or $\mathrm{Li}_2(\kappa_W)$, after products of MPLs, such as those in $\mathcal P_9$ and $\mathcal P_{10}$, are expanded with the shuffle relations.

\end{document}